\documentclass[aps,twocolumn,showpacs]{revtex4}
\usepackage{graphicx}
\usepackage{color}
\usepackage{times}
\usepackage{graphicx}
\usepackage{pstricks,pst-grad}

\begin{document}
\title{On the Maxwell charge relaxation in conductive 3D(2D) media}
\author{M.V. Cheremisin and \fbox{A.P. Dmitriev}}
\affiliation{A.F.Ioffe Physical-Technical Institute, 194021, St.Petersburg, Russia}

\date{\today}
\begin{abstract}
Relaxation of non-equilibrium charge in a wide class of conducting systems was studied. In the case of sufficiently
low conductivity, a Maxwellian relaxation regime is realized, accelerated by the diffusion spreading of the initial
inhomogeneity. The enhancement of charge relaxation in 2D electron gas due to retardation effects for is discussed.
For high-density and(or) low dissipation of 3D/2D carriers, the charge relaxation is only possible via damping of 
plasma excitations.

\end{abstract}
\maketitle

\section{Introduction}
\label{Introduction}
The principle of local neutrality of matter is fundamental when considering any physical processes. It was argued\cite{Maxwell1867}, that for
arbitrary medium with conductivity $\sigma$ and dielectric permittivity $\epsilon$, the establishment of neutrality occurs on a
time scale $\tau_{m} =\frac{\epsilon}{4\pi\sigma}$ called the Maxwell's relaxation time. Let's consider the copper\cite{Ashkroft1976}
at room temperature with carrier density $n=8.5\cdot 10^{22}$cm$^{-3}$, resistivity $\sigma^{-1}=2.2\cdot 10^{-8}$Ohm m and, hence
the momentum relaxation time $\tau=2.7 \cdot 10^{-14}$s as a typical example. The estimation for the Maxwell relaxation time
$\tau_{m}=2.0 \cdot 10^{-20}$s suggests that the electron with the Fermi velocity $1.6\cdot 10^{8}$cm/s travels the distance
$3\cdot 10^{-4}$A of the order of the size of an atomic nucleus. It is obvious that the question of the applicability of Maxwell's
approach requires careful study. In this article we analyze this issue for 3D/2D systems and eliminate common misconceptions\cite{Born1999} on this matter.

\section{Charge relaxation in 3D electron gas}
\label{Charge relaxation in 3D electron gas}
We will be interested in the temporal and spatial evolution of the excess charge of 3D electrons, hereinafter called the "droplet",
once injected in the bulk  electron gas. For this purpose, we will use the non-stationary Boltzmann equation:
\begin{equation}
\frac{\partial f}{\partial t}+\mathbf{v} \nabla f-e\mathbf{E}\frac{\partial f}{\partial \mathbf{p}} =-\frac{f-f_{0}}{\tau}.
\label{Boltzmann_base}\\
\end{equation}
Here, $f(\mathbf{r},t,\mathbf{v})$ denotes the probability density function defined in coordinate-momentum space. Then,
$f_{0}(\mathbf{r},t,v)=\frac{1}{4\pi}\int f(\mathbf{r},t,\mathbf{v})d\Omega_{v}$
is the result of averaging the distribution function $f$ over the all directions of the momentum. For simplicity, the energy
spectrum of the electrons is assumed quadratic and isotropic. Then, $\tau$ denotes the momentum relaxation time for scattering of
electrons on impurities and(or) phonons.
Integrating the Eq.(\ref{Boltzmann_base}) over momenta leads to the continuity equation
\begin{equation}
\frac{\partial n}{\partial t}+\text{div}(n\mathbf{V})=0,
\label{Boltzmann_continuity}\\
\end{equation}
where $\mathbf{V}=\frac{1}{n}\int \mathbf{v}f \frac{2d^{3}\mathbf{p}}{(2\pi\hbar)^{3}}$ is the average velocity, $n=\int f \frac{2d^{3}\mathbf{p}}{(2\pi\hbar)^{3}}$ is the density of of electron gas. Multiplying the Eq.(\ref{Boltzmann_base}) by the
microscopic velocity of electrons and, then integrating it over momenta gives the following result
\begin{equation}
\frac{\partial (n\mathbf{V})}{\partial t}+\int \mathbf{v}(\mathbf{v}\nabla) f \frac{2d^{3}\mathbf{p}}{(2\pi\hbar)^{3}}+
\frac{en\mathbf{E}}{m}+\frac{n{\mathbf{V}}}{\tau}=0.
\label{Boltzmann_full}
\end{equation}

Let us introduce the nonequilibrium distribution function $g(\mathbf{r},t,\mathbf{v})$ and the concentration $\rho(\mathbf{r},t)$ of
the injected particles in accordance with the following definitions
\begin{eqnarray}
f(\mathbf{r},t,\mathbf{v})=f_{F}(\varepsilon)+g(\mathbf{r},t,\mathbf{v}),
\label{Nenequilibrium_probability}\\
n(\mathbf{r},t)=n_{0}+\rho(\mathbf{r},t)=n_{0}+\int g\frac{2d^{3}\mathbf{p}}{(2\pi\hbar)^{3}},
\label{Nenequilibrium_density}
\end{eqnarray}
where $f_{F}$ is the Fermi function. Then, $n_{0}=\frac{k^{3}_{F}}{3\pi^{2}}$ denotes the equilibrium density and $k_{F}$ is the Fermi vector of strongly degenerated 3D electrons gas. In the linear approximation on the quantities $g,\rho$, the Eqs.(\ref{Boltzmann_base},\ref{Boltzmann_continuity},\ref{Boltzmann_full})
take the form
\begin{eqnarray}
\frac{\partial g}{\partial t}+\mathbf{v}\nabla g +\frac{g}{\tau}=e\mathbf{E v}\frac{\partial f_{F}}{\partial \varepsilon}+\frac{g_{0}}{\tau},
\label{Boltzmann_linearized_1}\\
\frac{\partial \rho}{\partial t}+n_{0}\text{div}\mathbf{V}=0,
\label{Boltzmann_continuity1}\\
n_{0}\frac{\partial \mathbf{V}}{\partial t}+\int \mathbf{v}(\mathbf{v}\nabla) g \frac{2d^{3}\mathbf{p}}{(2\pi\hbar)^{3}}+
\frac{en_{0}\mathbf{E}}{m}+\frac{n_{0}{\mathbf{V}}}{\tau}=0.
\label{Boltzmann_full1}
\end{eqnarray}
Here, $\frac{\partial f_{F}}{\partial \varepsilon}=-\delta(\varepsilon-\varepsilon_{F})$ is the derivative of the Fermi function with respect
to energy at $T \rightarrow 0$. Note that according to our notations $g_{0}(\mathbf{r},t,v)=\frac{1}{4\pi}\int g(\mathbf{r},t,\mathbf{v})d\Omega_{v}$
is given by averaging of the nonequilibrium component $g$ over the solid angle of the momentum space.

Applying the divergence operator to the Eq.(\ref{Boltzmann_full1}) and, then using Eq.(\ref{Boltzmann_continuity1}) and Poisson's
equation $\text{div}\mathbf{E}=-\frac{4\pi e}{\epsilon} \rho$ we finally get
\begin{equation}
\frac{\partial^{2}\rho}{\partial t^{2}}+\frac{1}{\tau}\frac{\partial \rho}{\partial t}+\omega_{p}^{2}\rho- \int (\mathbf{v}\nabla)^{2}
g \frac{2d^{3}\mathbf{p}}{(2\pi\hbar)^{3}}=0,
\label{Relaxation_base}\\
\end{equation}
where $\omega_{p}=\sqrt{\frac{4\pi n_{0}e^{2}}{m \epsilon}}$ is the plasmon frequency\cite{Tonks1933}.

To solve the Eq.(\ref{Relaxation_base}) it is necessary to find the nonequilibrium distribution function $g$ from
Eq.(\ref{Boltzmann_linearized_1}). Next, we consider the so-called hydrodynamic approximation\cite{Pines1966,Fetter1976}, which is valid
for inhomogeneities of size $a$ much larger than the mean free path of carriers $l=v_{F}\tau$. In this context, the modified
Eq.(\ref{Relaxation_base}) takes the form
\begin{equation}
\frac{\partial^{2}\rho}{\partial t^{2}}+\frac{1}{\tau}\frac{\partial \rho}{\partial t}+\omega_{p}^{2}\rho-s_{3}^{2}\triangle \rho =0.
\label{Boltzmann_perturbation1}
\end{equation}
where $s_{3}=v_{F}^{2}/\sqrt{3}$ is the speed of sound of strongly degenerated 3D electron gas. In this regard, we note that within the framework of the hydrodynamic approach\cite{Jackson1962,Pines1966,Fetter1976} the speed of sound for a highly degenerate electron with dimension $d$ is given as
\begin{equation}
s_{d}=\sqrt{\frac{1}{m}\left (\frac{\partial P}{\partial n}\right )_{T}}=\frac{v_{F}}{\sqrt{d}},
\label{Sound_speed}
\end{equation}
where the dimensionality should be taken into account when calculating the pressure $P$ and density $n$ of the electron gas.

Let us represent the non-uniform density of charge carriers by means Fourier integral form
$\rho(\mathbf{r},t)=\int \rho_{k}(t)e^{i\mathbf{kr}}\frac{d^{3}\mathbf{k}}{(2\pi)^3}$ and, substitute it into the Eq.(\ref{Boltzmann_perturbation1}). 
The equation for the Fourier transform of the inhomogeneity takes the form
\begin{equation}
\frac{\partial^{2}\rho_{k}}{\partial t^{2}}+\frac{1}{\tau}\frac{\partial \rho_{k}}{\partial t}+\left (\omega_{p}^{2}+\frac{1}{3}v_{F}^{2}k^{2}\right ) \rho_{k}=0,
\label{Boltzmann_pendulum}
\end{equation}
which resembles that for a pendulum with friction. The solution Eq.(\ref{Boltzmann_pendulum}) is straightforward:
\begin{eqnarray}
\rho=\int \left [ A_{+}(\mathbf{k})e^{-i\omega_{+} t}+A_{-}(\mathbf{k})e^{-i\omega_{-}t}\right ]e^{i\mathbf{kr}}\frac{d^{3}\mathbf{k}}{(2\pi)^3},
\label{Boltzmann_pertubation_solution1}\\
\omega_{\pm}(k)=-\frac{i}{2\tau} \pm \sqrt{\omega_{p}^{2}+\frac{v_{F}^{2}k^{2}}{3}-\frac{1}{4\tau^{2}}},
\label{Boltzmann_pertubation_frequency}
\end{eqnarray}
where $\omega_{\pm}(k)$ are complex frequencies and $A_{+}(\mathbf{k})$ are constants to be found using the appropriate initial conditions.

Let now consider in detail the dispersion law given by Eq.(\ref{Boltzmann_pertubation_frequency}). Introducing the dimensionless
frequency $\Omega=\omega\tau$ and plasmon parameter $\Omega_{p}=\omega_{p}\tau$ and, in addition, recalling proportionality
$v_{F}\sim n_{0}^{1/3}\sim \omega_{p}^{2/3}$, we re-write the Eq.(\ref{Boltzmann_pertubation_frequency}) as follows:
\begin{equation}
\Omega_{\pm}=-\frac{i}{2} \pm \sqrt{\Omega_{p}^{2}+\Omega_{p}^{4/3}K^{2}-\frac{1}{4}},
\label{Dimensionless_spectrum}
\end{equation}
where $K=L k$ is the dimensionless wave vector. The quantity $L=(\frac{\pi a_{B} \hbar \tau}{4 \sqrt{3} m})^{1/3}$ has the dimension of length,
$a_{B}=\frac{\epsilon \hbar^{2}}{e^{2}m}$ is the Bohr radius. Note the relationship $K=\Omega_{p}^{1/3}k/k_{TF}$, where $k_{TF}=\sqrt{3}\omega_{p}/v_{F}$
is the conventional Thomas-Fermi screening wave vector in three dimensions.

\begin{figure}[tbp]
\begin{center}\leavevmode
\includegraphics[width=0.9\linewidth]{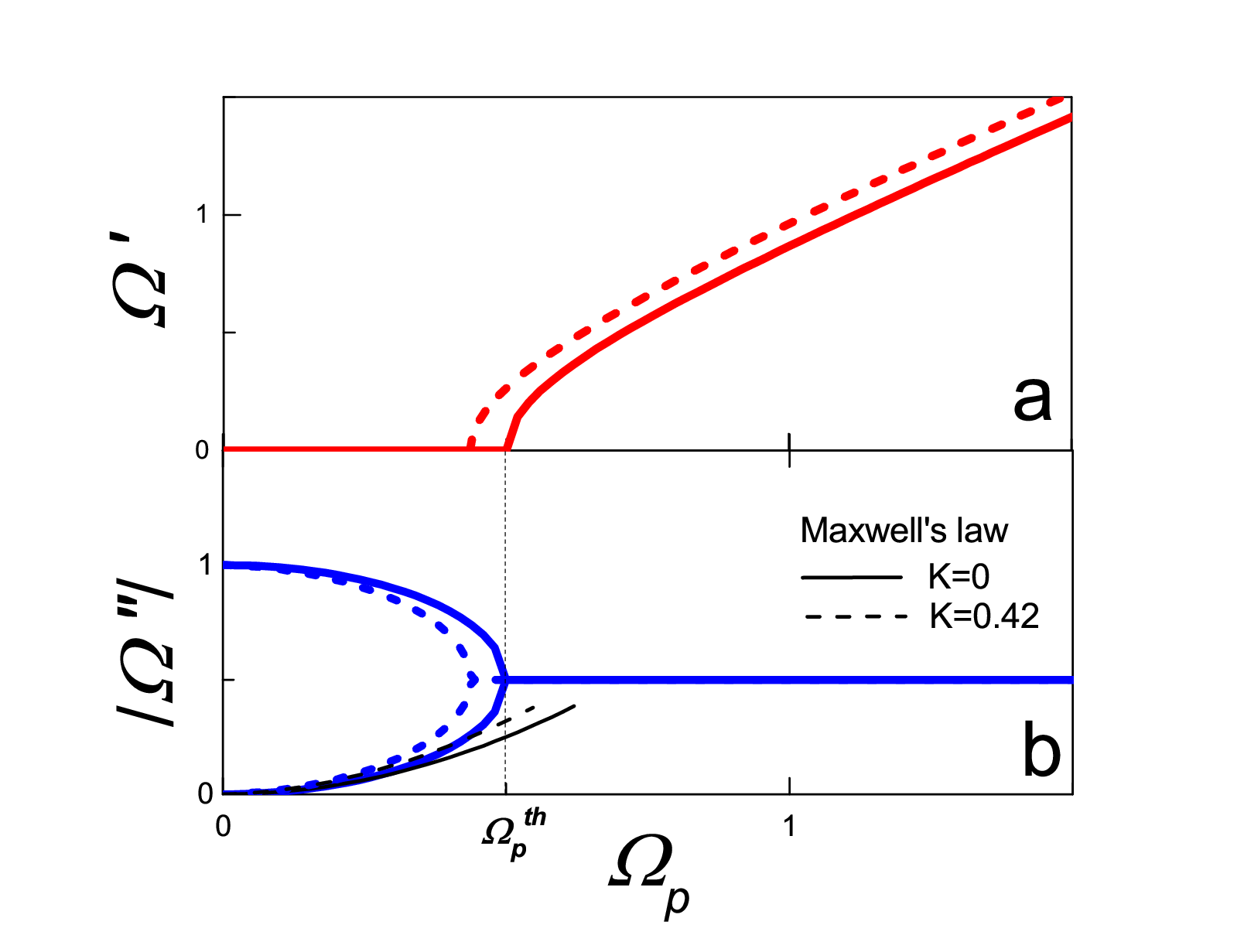} \caption[]{\label{Fig1} Real(panel a) and imaginary(panel b) part of
the dimensionless frequency $\Omega_{\pm}$ given by Eq.(\ref{Dimensionless_spectrum}) for uniform carrier density($K=0$, solid)
and presence of the inhomogeneity ($K=0.42$, dashed) vs reduced plasmon frequency $\Omega_{p}$. Thin solid(dashed) curve
corresponds to the Maxwell's relaxation law for flat Fermi sea $K=0$ and presence of non-uniformity $K=0.42$, respectively.}
\end{center}
\end{figure}

The Eq.(\ref{Dimensionless_spectrum}) defines the real $\Omega'$ and imaginary $\Omega''$ components of the complex frequency for two
plasmon modes. The dependencies $\Omega'(\Omega_{p})$, $\Omega''(\Omega_{p})$ are shown in Fig.\ref{Fig1}. Let us first 
discuss the uniform Fermi sea, i.e. when $K=0$, depicted by the solid curves in Fig.\ref{Fig1}. For highly dissipative and(or) dilute 
3D electron gas at $\Omega_{p}\ll 1$, there exists two relaxation modes when $|\Omega''|>0, \Omega'=0$. These modes merge at a certain threshold 
value of $\Omega_{p}^{th}=1/2$ above which ordinary plasmonic excitations can exist. For $\Omega_{p}\rightarrow 0$ the expansion of Eq.(\ref{Dimensionless_spectrum}) yields the solutions $\Omega_{-}''= -i$ and $\Omega_{+}''= -i\Omega^{2}_{p}$ for fast(-) and slow(+) relaxation mode respectively. We rewrite this result in dimensional units as it follows
\begin{equation}
\omega_{-}=-i/\tau, \qquad \omega_{+}=-i\tau\omega_{p}^{2}.
\label{Maxwell_relaxation}\\
\end{equation}

According to Eqs.(\ref{Boltzmann_pertubation_solution1})(\ref{Maxwell_relaxation}), the relaxation process as a whole will be determined only by the slowest component $\omega_{+}$, which readily gives the conventional Maxwell relaxation\cite{Maxwell1867} time $\tau_{m} =1/\omega_{p}^{2}\tau=\frac{\epsilon}{4\pi\sigma}$. We now demonstrate that for typical metals the Maxwell relaxation scenario is never realized. Indeed, for density $n_{0}=8.5\cdot 10^{22} cm^{-3}$ and scattering time $\tau=2.7\cdot 10^{-14} s$ of electrons in copper\cite{Ashkroft1976} at ambient temperature we estimate the plasmon frequency $\omega_{p}=1.6\cdot 10^{16}s^{-1}$ and, then the plasmon parameter $\Omega_{p}=440$. Since $\Omega_{p}\gg 1$, we conclude that conventional Maxwell's relaxation scenario is not relevant for ordinary metals. By contrast, the low-damped high-frequency plasmon excitations can be only responsible for charge relaxation
in metals.

We now take into account the presence of nun-uniformity of size $a\sim 1/k$. As an example, the plasmon spectrum modified due to the presence of 
inhomogeneity is shown in the Fig.\ref{Fig1} by the dashed curves. More specifically, the relaxation part of the spectrum narrows, 
accompanied by a downshift in the plasmon excitation threshold. Recall that present hydrodynamic approach is valid for large scale 
non-uniformity, when $1/k \sim a \gg l$. Using the dimensionless Eq.(\ref{Dimensionless_spectrum}), the hydrodynamic approach requirement
can be rewritten as $\Omega_{p}^{4/3}K^{2}\ll 1$. Considering the characteristic scale of inhomogeneity $a$ to be given, one may 
estimate the upper value of the plasmon parameter $\Omega_{p}^{max} = (a/L)^{3/2}$ up to which the applicability of 
Eq.(\ref{Boltzmann_perturbation1}) is justified. Having chosen the non-uniformity size $a=250$A we obtain $L=4.2$A and,
then find the value $\Omega_{p}^{max}=460$ of the order of our estimate $\Omega_{p}=440$ for copper. Accordingly, we conclude 
that for the chosen size of inhomogeneities and, even larger sizes the hydrodynamic approach is well justified. 

\subsection{Space-time evolution of 3D charge inhomogeneity}
\label{Space-time evolution of 3D charge inhomogeneity}
Now let's discuss the exact solution of the Eq.(\ref{Boltzmann_pertubation_solution1}) with a certain initial conditions. As an
illustrative example, one can study the relaxation of a centrally symmetric charge droplet with a fixed profile $\rho(r,0)=\varrho(r)$
which remains unchanged at the initial moment of time, i.e. when $\frac{\partial\rho(r,0)}{\partial t}=0$. Using Eq.(\ref{Boltzmann_pertubation_solution1})
the resulting non-equilibrium carrier density yields
\begin{equation}
\rho(\mathbf{r},t) =\int \left [\frac{\omega_{-}e^{-i\omega_{+}t}-\omega_{+}e^{-i\omega_{-}t}}{\omega_{-}-\omega_{+}}\right ]
\varrho_{k}e^{i\mathbf{kr}}\frac{d^{3}\mathbf{k}}{(2\pi)^{3}}.
\label{Boltzmann_spherical_solution}
\end{equation}
where $\varrho_{k}=\int \varrho(r) e^{-i\mathbf{kr}}d^{3}\mathbf{r}$ is the Fourier image of the initial profile of the droplet.

Let us first consider the case of low frequencies, when $\omega_{p}\tau \ll 1$. Following Eq.(\ref{Boltzmann_pertubation_frequency}) we obtain
two branches
\begin{equation}
\omega_{-}\simeq -i/\tau,  \qquad \omega_{+}\simeq -i\tau(\omega_{p}^{2}+v_{F}^{2}k^{2}/3),
\label{Maxwell_relaxation_frequencies}
\end{equation}
where the slower(+) one describes the Maxwell relaxation adjusted to take into account the presence of a droplet. 
Since $|\omega_{-}| \gg |\omega_{+}|$, one may consider the temporal behavior of the droplet density at large time scales $t>\tau$, i.e. 
when it changes slightly. In this case the second term in Eq.(\ref{Boltzmann_spherical_solution}) should be neglected. The truncated
Eq.(\ref{Boltzmann_spherical_solution}) with a single slow-relaxation mode frequency $\omega_{+}$ takes the form
\begin{equation}
\rho(\mathbf{r},t) =\int e^{-i\omega_{+}t}\varrho_{k}e^{i\mathbf{kr}}\frac{d^{3}\mathbf{k}}{(2\pi)^{3}}.
\label{Boltzmann_spherical_solution1}
\end{equation}
For the sake of clarity, let us consider a Gaussian distribution
\begin{equation}
\varrho(r)=\varrho(0) e^{-(r/a)^{2}}
\label{Gaussian_profile}
\end{equation}
of initial droplet density whose Fourier image takes the form $\varrho_{k}=\varrho(0)(\pi a^{2})^{3/2} e^{-k^{2}a^{2}/4}$. With the above input,
the solution to Eq.(\ref{Boltzmann_spherical_solution1}) is straightforward
\begin{equation}
\rho(\mathbf{r},t) =\varrho(0) e^{-\frac{t}{\tau_{m}}} \left (\frac{a}{\sqrt{a^{2}+4Dt}}\right )^{3} \exp\left (-\frac{r^{2}}{a^{2}+4Dt}\right ).
\label{Boltzmann_spherical_solution2}
\end{equation}
The derived equation describes the droplet density, decaying according to Maxwell's law and, simultaneously undergoing diffuse spreading
with a diffusion coefficient $D=v_{F}^{2}\tau/3$.

Now let us assume the opposite case, where the changes in droplet density occur faster than the momentum relaxation time $\tau$. More specifically,
we will be looking at the condition $1 \leq \omega_{p}\tau < \Omega_{p}^{max}$. Using the Eq.(\ref{Boltzmann_pertubation_frequency}) we find the
frequencies $\omega_{\pm}$ as it follows
\begin{equation}
\omega_{\pm}(k)=-\frac{i}{2\tau} \pm \left (\omega_{p}+\frac{v_{F}^{2}k^{2}}{6\omega_{p}}\right ).
\label{Fast_oscillation_frequencies}
\end{equation}
Here, the expansion is carried out with respect to a small parameter $v_{F}k /\omega_{p} \ll 1$. The modified Eq.(\ref{Boltzmann_spherical_solution})
takes the form:
\begin{equation}
\rho(\mathbf{r},t) =\frac{1}{2}\int \left [e^{-i\omega_{+}t}+e^{-i\omega_{-}t}\right ] \varrho_{k}e^{i\mathbf{kr}}\frac{d^{3}\mathbf{k}}{(2\pi)^{3}},
\label{Fast_oscillation_perturbation}
\end{equation}
As before, we will consider the evolution of a droplet with a Gaussian profile given by Eq.(\ref{Gaussian_profile}). The calculation of
the integral in Eq.(\ref{Fast_oscillation_perturbation}) provides the following result:
\begin{equation}
\rho =\frac{\varrho(0)}{2} \left ( \frac{a^{4}}{a^{4}+ 4v_{F}^{4}t^{2}/9\omega_{p}^{2}} \right )^{3/4} \exp
\left ( \frac{- r^{2}}{\sqrt{a^{4}+ 4v_{F}^{4}t^{2}/9\omega_{p}^{2}}} \right )\times
\label{Fast_oscillation_perturbation1}
\end{equation}
\[ \times \exp\left (-\frac{t}{2\tau} \right )  \exp \left (-i\omega_{p}t -i \frac{3}{2}\arctan \left ( \frac{2v_{F}^{2}t}{3 \omega_{p}a^{2}}
\right ) \right ) + c.c. \]
The factors in the top line of the Eq.(\ref{Fast_oscillation_perturbation1}) describe the evolution of the droplet shape in time and space,
and those in the bottom describe the damped oscillations of the droplet at whole. We now explore the evolution of a droplet over time starting
from initial state. Obviously, the spread of the droplet will be determined by the group velocity
$V_{g}=\frac{d|\omega_{+}|}{dk}\simeq \frac{v_{F}^{2}}{3\omega_{p}a}$ followed Eq.(\ref{Fast_oscillation_frequencies}). 

Let us consider two different regimes of the droplet evolution. For times shorter than
the time required for a droplet to spread over a distance of the order of its size $t \ll d/V_{g}$, the droplet charge density yields:
\begin{equation}
\rho =\varrho(0)  \exp \left ( -\frac{r^{2}}{a^{2}} \right ) \exp\left (-\frac{t}{2\tau} \right ) \cos \left (\omega_{p}t + 3\frac{V_{g}t}{a} \right ).
\label{Fast_oscillation_perturbation_initial}
\end{equation}
Evidently, the droplet shape remains unchanged, while the frequency of plasmonic oscillations is slightly shifted.
In the opposite case of larger times of droplet evolution, i.e. when $t \geq d/V_{g}$, the shape and oscillation frequency of the droplet changes significantly:
\begin{equation}
\rho =\varrho(0)  \left ( \frac{a}{2 V_{g}t} \right )^{3/2} \exp \left ( -\frac{r^{2}}{2V_{g}t a} \right ) \exp\left (-\frac{t}{2\tau} \right ) \times
\label{Fast_oscillation_perturbation_final}
\end{equation}
\[ \times  \cos \left (\omega_{p}t + \frac{3}{2} \arctan \left ( 2\frac{V_{g}t}{a} \right ) \right ).  \]
Indeed, Eq.(\ref{Fast_oscillation_perturbation_final}) demonstrates that the amplitude of the droplet density decreases as $t^{-3/2}$ and spreads out in a
diffusion manner as $\sqrt{t}$, while the phase shift of the oscillations becomes more pronounced.

\begin{figure}[tbp]
\begin{center}\leavevmode
\includegraphics[width=0.9\linewidth]{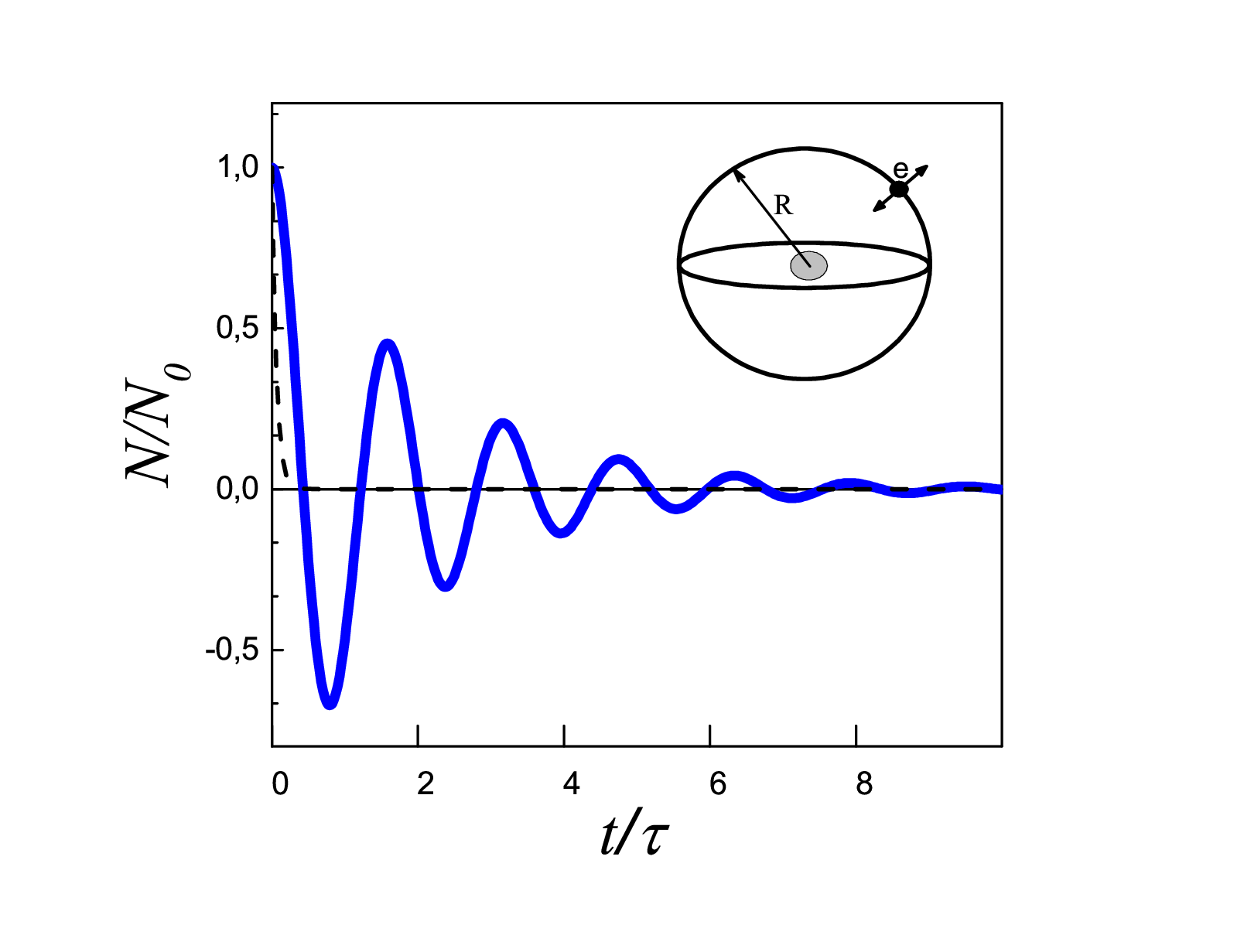} \caption[]{\label{Fig2} Dimensionless total number of carriers of a
charged droplet $N(t)/N_{0}$ given by Eq.(\ref{Boltzmann_total_charge}) vs reduced time $t/\tau$ for $\Omega_{p}=4.0$ and
$K=0.4$. Dashed curve depicts the Maxwell's relaxation law. Inset: Sketch illustrating the remote charges movement on a
distant sphere of radius $R$.}
\end{center}
\end{figure}

Let us now consider the case of higher frequencies $\omega_{p}\tau \gg \Omega_{p}^{max}$, when the diffusion term in the
Eq.(\ref{Boltzmann_perturbation1}) and, hence Eq.(\ref{Fast_oscillation_frequencies}) should be neglected. For the Gaussian profile
of the droplet the Eq.(\ref{Boltzmann_spherical_solution}) provides the density as it follows
\begin{equation}
\rho(r,t) = \left [\frac{\omega_{-}e^{-i\omega_{+}t}-\omega_{+}e^{-i\omega_{-}t}}{\omega_{-}-\omega_{+}}\right ]_{k=0}\varrho(r).
\label{Boltzmann_spherical_solution3}
\end{equation}
As expected, the charge density of the droplet oscillates as a whole without changing its shape. One can easily calculate total number
of particles $N=\int \rho(r,t)d^{3}\mathbf{r}$ of the droplet. Than gives the unexpected result
\begin{equation}
N(t)=N_{0}e^{-t/2\tau}\cos(\omega_{p} t)
\label{Boltzmann_total_charge}
\end{equation}
that the \emph{total} total number of particles in a droplet would oscillates with time as depicted, for example in Fig.\ref{Fig2}.
To explain this paradox let us consider a sphere of arbitrary radius $R$, much larger than the characteristic scale of the droplet
size $a$. The respective drawing is shown in Fig.\ref{Fig2}, inset.
Oscillations of the total charge of the droplet lead to instantaneous oscillations of the electric field $\mathbf{E}=-eN(t)\mathbf{R}/\epsilon R^{3}$ on the sphere. At high frequencies $\omega_{p}\tau \gg 1$ the additive component $\delta v$ of the microscopic velocity of an electron moving through a sphere
under the action of a radial alternating field $\mathbf{E}$ can be written as
\begin{equation}
\delta v=\frac{e^{2}N_{0}}{m\omega_{p}}\frac{R}{\epsilon R^{3}} e^{-t/2\tau} \sin(\omega_{p}t).
\label{Velocity_sphere}
\end{equation}
The total outgoing flux of carriers at the boundary of the sphere yields
\begin{equation}
J=\frac{4\pi e^{2} N_{0}}{\epsilon m \omega_{p}}e^{-t/2\tau}\sin(\omega_{p}t),
\label{Current_total_sphere}
\end{equation}
Let's find the total number of particles $N_{tot}(t)=\int Jdt$ that passes through the sphere. Using the
Eq.(\ref{Current_total_sphere}), we obtain $N_{tot}(t)\equiv N(t)$. We conclude that in a sphere of arbitrary radius,
a decrease (increase) in the total charge of a droplet is synchronized with the departure(arrival) of a remote charge through the sphere.
It is noteworthy that the relaxation of charge perturbation at high frequencies depends on the damping decrement of plasma excitations.

\section{Charge relaxation in two-dimensional electron gas}
Let us consider a layer of two-dimensional electron gas(2DEG), surrounded on both sides by a medium with dielectric $\epsilon$ and magnetic
$\mu$ permittivity. We argue that the hydrodynamic approach used above for a three-dimensional electron gas can be applied\cite{Fetter1976} to the
2D case under consideration. Omitting intermediate calculations, one can readily write down the final expression
\begin{equation}
\frac{\partial^{2} \rho_{s}}{\partial t^{2}}+\frac{1}{\tau}\frac{\partial \rho_{s}}{\partial t}+\frac{n_{s} e}{m} \text{div}\mathbf{E}
-s_{2}^{2}\triangle \rho_{s}=0.
\label{Boltzmann2D_perturbation}
\end{equation}
for smooth perturbation of the two-dimensional density $\rho_{s}$, hereinafter referred to as a spot. Here, $n_{s}=\frac{k_{F}^{2}}{2\pi}$
denotes the equilibrium 2DEG density. Similar to the 3D case, the use of the diffusion term in Eq.(\ref{Boltzmann2D_perturbation}) is justified
when the spot length scale, $b$, exceeds the electron mean free path. Note that the prefactor in the diffusion term
in Eq.(\ref{Boltzmann2D_perturbation}) denotes the the 2D sound velocity $s_{2}=v_{F}/\sqrt{2}$ according to Eq.(\ref{Sound_speed}).

Particular attention should be paid to the field term in the Eq.(\ref{Boltzmann2D_perturbation}). Unlike the 3D case, in the considered case of low-symmetry 2D geometry it is necessary to take into account both electric and magnetic fields. Let us write out expressions for the electric field and, in addition, 
the Lorentz gauge:
\begin{eqnarray}
\mathbf{E}= - \frac{1}{c}\frac{\partial \mathbf{A}}{\partial t} -\nabla {\phi},
\label{Electric_Field}\\
\text{div}\mathbf{A}+\frac{\epsilon \mu}{c} \frac{\partial \phi}{\partial t}=0,
\label{Lotenz_gauge}
\end{eqnarray}
where $\mathbf{A}$ and ${\phi}$ are the vector and scalar potentials, respectively. In the case of a charged thin layer under consideration,
the Poisson equation can be represented through a retarded scalar potential $\phi(\mathbf{r},t)$ as follows:
\begin{equation}
\text{div}\mathbf{E}=-\fbox{} \phi=-\frac{4\pi e}{\epsilon}\rho_{s}\delta(z).
\label{Poisson}
\end{equation}
Here, $\fbox{}=\triangle-\frac{\epsilon \mu}{c^{2}}\frac{\partial^{2}}{\partial^{2}t}$ is the d'Alembertian operator, which accounts the
electromagnetically opaque medium. The non-equilibrium charge density of a spot can be represented as a Fourier
integral $ \rho_{s}(\mathbf{r},t)=\int \rho_{s,q\omega} e^{i\mathbf{q}\mathbf{r}-i\omega t}\frac{d^{2}{\mathbf{q}}}{(2\pi)^2}
\frac{\omega}{2\pi}$, where $\mathbf{r}$ and $\mathbf{q}$ are the in-plane radius and wave vector, respectively. A similar expansion can be
applied for in-plane potential $\phi(\mathbf{r},t)$. Taking into account the above, we perform the Fourier transform of the entire
Eq.(\ref{Boltzmann2D_perturbation}) and, as a consequence, obtain the dispersion equation for 2D plasma oscillations:
\begin{equation}
\omega^{2}+\frac{i\omega}{\tau}-\frac{v_{s}}{\tau}\kappa-s_{2}^{2}q^{2}=0.
\label{2D_dispersion}
\end{equation}
Here we use the relationship $\phi_{s,q\omega}=\frac{2\pi e}{\epsilon \kappa}\rho_{s,q\omega}$, which links the Fourier images for
the 2D density and in-plane potential according to the Eq.(\ref{Poisson}). Then, $v_{s}=\frac{2\pi \sigma_{s}}{\epsilon}$ is the phenomenological parameter of velocity dimension first introduced in Ref.\cite{Dyakonov1987}, $\sigma_{s}=\frac{n_{s}e^{2}\tau}{m}$ is the conductivity of 2D electron gas, $\kappa=(q^{2}-\frac{\epsilon \mu}{c^{2}}\omega^{2})^{1/2}$ is the extinction coefficient. Note that at high
frequencies $\omega\tau \gg 1$ Eq.(\ref{2D_dispersion}) gives the dispersion relation $q^{2}=\frac{\epsilon\mu}{c^{2}}\omega^{2}+\frac{\omega^{4}\tau^{2}}{v_{s}^{2}}$
known from Stern's pioneering work\cite{Stern1967}.

It is convenient to re-write Eq.(\ref{2D_dispersion}) using the dimensionless
frequency $\Omega=\omega\tau$ and the reduced wave vector $Q=q/q_{s}$, where $q_{s}=2/a_{B}$ defines the two-dimensional analog\cite{Fetter1976} of Thomas-Fermi screening wave vector. As a result, the modified Eq.(\ref{2D_dispersion}) takes the form
\begin{equation}
\Omega^{2}+i\Omega- S Q^{2}-\sqrt{S^{2}Q^{2}-\tilde{v}_{s}^{2}\Omega^{2}} =0,
\label{2D_dispersion_reduced}\\
\end{equation}
where $S=q_{s}v_{s}\tau$ is the dimensionless diffusion parameter. Then, $\tilde{v}_{s}=v_{s} \sqrt{\epsilon \mu}/c$ is the retardation parameter
first put forward in Ref.\cite{Falko1989}.

Let's evaluate the quantities included in the Eq.(\ref{2Dspectrum_screening}). For typical density
$n_{s}=3 \cdot 10^{11}\text{cm}^{-2}$, effective mass $m=0.067m_{0}$ and dielectric permittivity $\epsilon=12.8$ of
2DEG embedded into GaAs/AlGaAs heterostructure we estimate the Fermi velocity $v_{F}=2.4\cdot 10^{7}\text{cm/s}$ and Thomas-Fermi screening
length $q_{s}^{-1}=50\text{A}$. Taking a moderate value of carrier mobility $\mu_{e}=1.4 \cdot 10^{5}\text{cm}^{2}/\text{Vs}$ we find the momentum
relaxation time $\tau=5.4\cdot 10^{-12}\text{s}$ and mean free path $l=1.3\mu \text{m}$. The all above allows us to estimate the phenomenological velocity
$v_{s}=3.0\cdot 10^{9}\text{cm/s}$ and $S=3.2 \cdot 10^{4}$. Note that the hierarchy of lengths in the problem
is written as $q_{s}^{-1}\ll l\leq b \simeq q^{-1}$. Let us recall that the diffusion term in Eq.(\ref{Boltzmann2D_perturbation}) and, consequently, in dispersion Eq.(\ref{2D_dispersion_reduced}) should be retained provided that the mean free path of an electron is smaller than the spot size. In dimensionless units, this requirement leads to the condition $Q \leq 1/lq_{s}=0.004$ when the diffusion term must be taken into account. Under this condition, the quadratic diffusion term $SQ^{2}$ in the Eq.(\ref{2D_dispersion_reduced}) becomes small compared to the linear term $SQ$ and can therefore be omitted. However, in the general case of 2D systems with low density and/or mobility, the use of the diffusion term is justified.

Particular attention should be paid to the delay parameter $\tilde{v}_{s}$ contained in the dispersion Eq.(\ref{2D_dispersion_reduced}). For the 2D system with moderate mobility considered above, the phenomenological velocity $v_{s}$ turned out to be only an order of magnitude less than the speed of light, while $\tilde{v}_{s}=0.4$. According to Ref.\cite{Falko1989}, the role of retardation effects for the 2D plasmon spectrum becomes extremely important when $\tilde{v}_{s}\sim 1$. Let's try to clarify this issue. To begin with, we neglect the retardation effects by setting $\tilde{v}_{s}=0$ in Eq.(\ref{2D_dispersion_reduced}). The resulting spectrum of plasma excitations yields
\begin{equation}
\Omega_{\pm}(Q)=-\frac{i}{2} \pm \sqrt{SQ+SQ^{2}-\frac{1}{4}}.
\label{2Dspectrum_screening}\\
\end{equation}

\begin{figure}[tbp]
\begin{center}\leavevmode
\includegraphics[width=0.9\linewidth]{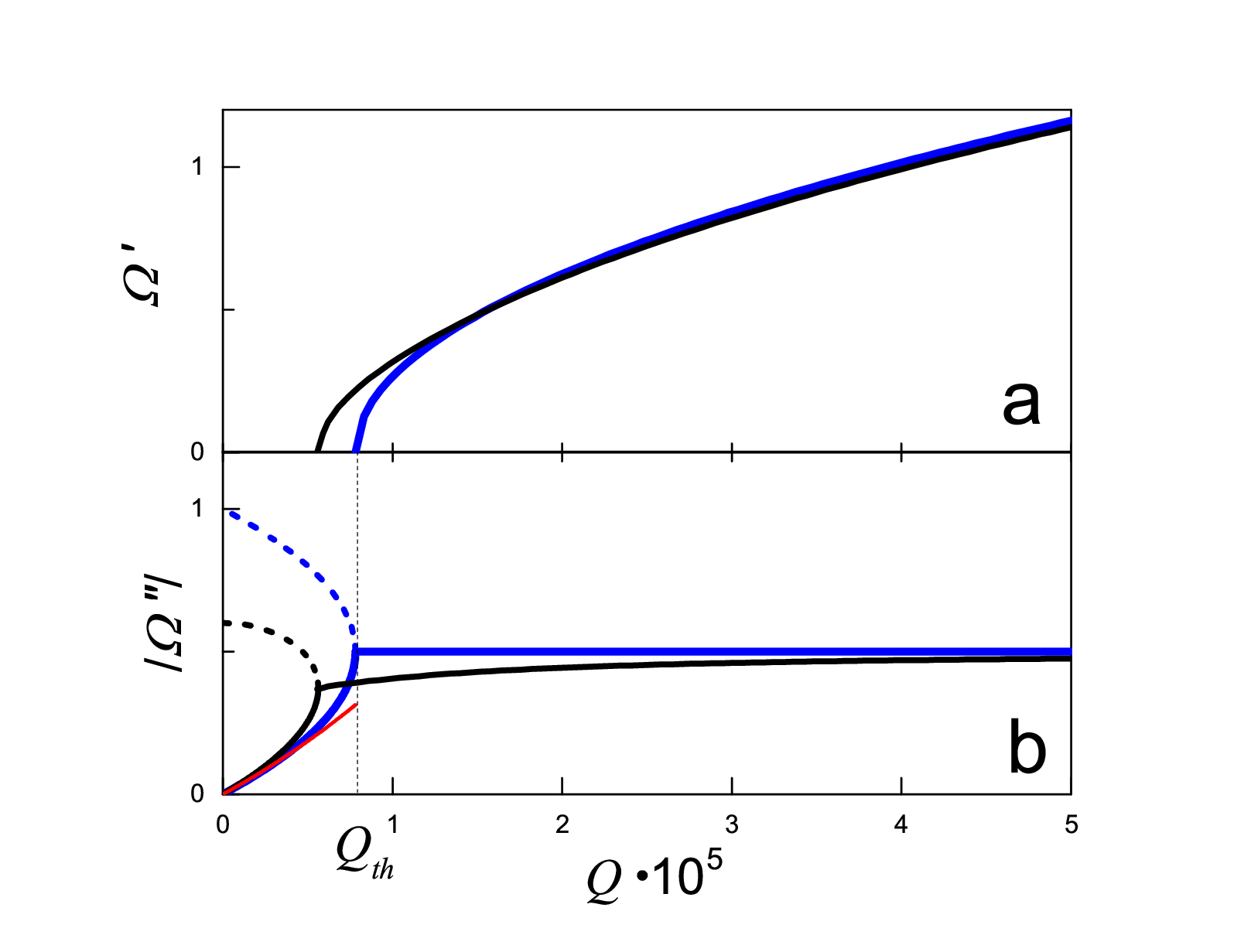} \caption[]{\label{Fig3} Real(a) and imaginary(b) part of
the 2D plasma excitation frequency $\Omega$ vs reduced wave vector $Q$ at fixed diffusion parameter $S=3.2 \cdot 10^{4}$
in absence($\tilde{v}_{s}=0$, blue) and taking into account($\tilde{v}_{s}=0.4$, black) retardation. The dashed blue(black) curve
depicts the fast relaxation branch $\Omega_{-}$ in absence(taking into account) retardation. Red line corresponds to the slow
relaxation mode given by Eq.(\ref{2Dspectrum_screening1}).}
\end{center}
\end{figure}

In Fig.\ref{Fig3} we plot the real(imaginary) parts of the plasmon spectrum specified by Eq.(\ref{2Dspectrum_screening}). The spectrum exhibits
a relaxation region below certain threshold when $Q_{th}=(\sqrt{1+1/S}-1)/2$ and $|\Omega''(Q_{th})|=1/2$. In the long-wave limit 
$Q \ll 1$ the solution of the Eq.(\ref{2Dspectrum_screening}) is straightforward providing the plasmonic frequencies
\begin{equation}
\Omega_{-}=-i, \qquad \Omega_{+}=-iSQ
\label{2Dspectrum_screening1}\\
\end{equation}
for fast(-) and slow(+) relaxation branch, respectively. The fast relaxation branch is shown by dashed curve in Fig.\ref{Fig3}. Similar to 3D case the entire relaxation is determined predominantly by the slowest(+) component. Note that the dispersion given by slow(+) component in Eq.(\ref{2Dspectrum_screening1}) was obtained in Ref.\cite{Dyakonov1987} based on quasi-static reasoning. The relaxation of a 2D charge perturbation was described as a decrease 
in its amplitude and simultaneous spreading with velocity $v_{s}$. Although this reasoning is indeed valid for low frequencies, one expect that the damping of the only possible at $Q\gg Q_{th}$ plasmon excitations could be more adequate.

We now study the influence of retardation effects on the plasmonic spectrum. The example of the spectrum at $\tilde{v}_{s}=0.4$ is presented in Fig.\ref{Fig3}. At first, the Eq.(\ref{2D_dispersion_reduced}) allows us to find the plasmon spectrum in several limiting cases. In short wavelength limit $Q\ll 1$ it is easy to obtain the dispersion equation for fast(-) and slow(+) modes
\begin{equation}
\Omega_{-}=-i(1-\tilde{v}_{s}) \qquad \omega_{+}=-\frac{iS Q}{\sqrt{1-\tilde{v}_{s}^{2}}},
\label{Dyakonov_relaxation corrected}\\
\end{equation}
corrected with respecte to quasi-static approximation result given by Eq.(\ref{2Dspectrum_screening1}). The fast(-) 
relaxation branch falls down with increasing retardation and, moreover, disappears when $\tilde{v}_{s}=1$. The behavior of the slow(+) 
relaxation branch in Fig.\ref{Fig3} is of particular interest. According to the Eq.(\ref{Dyakonov_relaxation corrected}), for 
a five percent difference in the retardation parameter $\tilde{v}_{s}$ from unity, the charge relaxation becomes $\sim 3$ times faster 
compared to quasi-static approximation rate specified by Eq.(\ref{2Dspectrum_screening1}). It is noteworthy that Fig.\ref{Fig3} shows that in
the absence of retardation effects, the relaxation branches $\Omega_{\pm}$ converge at the point $|\Omega''(Q_{th})|=1/2$. As the retardation parameter $\tilde{v}_{s}$ increases, the shape of both branches changes. Substitution $\Omega=0+i\Omega''$ into the Eq.(\ref{2D_dispersion_reduced}) 
allows us to find out the inverse dependence $Q(\Omega'')$ for the relaxation branch as a whole as it follows
\begin{equation}
Q(\Omega'')=\sqrt{\frac{1}{2}-\frac{\Omega''+\Omega''^{2}}{S} - \sqrt{\frac{1}{4}-\frac{\Omega''+\Omega''^{2}}{S} +
\left (\frac{\Omega''\tilde{v}_{s}}{S} \right )^{2}}}
\label{2Drelaxation spectrum}\\
\end{equation}
For fixed $S=3.2 \cdot 10^{4}$ and $\tilde{v}_{s}=0.4$ the result is plotted in Fig.\ref{Fig3}. From the figure it becomes obvious that the relaxation region narrows with increasing retardation and finally disappears at $\tilde{v}_{s}=1$. Since modern two-dimensional systems have significantly greater mobility ($\sim 10^{6}$) compared to the example we have given, the calculation of the dispersion of plasma oscillations should be determined precisely by the retardation effects. As in the 3D case, the charge relaxation under such conditions should be determined by the increment of the damping of plasma oscillations.

\section{Conclusions}
\label{Conclusions}
The conventional Maxwell relaxation is only valid for low-density highly dissipative 3D/2D systems. The presence of non-uniform density 
of 3D carries increases in the Maxwell relaxation rate. The retardation effects strongly enhance the relaxation in 2D systems.
For high-density and(or) low dissipation of 3D/2D carriers, the charge relaxation is only possible via damping of plasma excitations.

\bibliography{RELAX}

\end{document}